\newif\ifapsclass
\IfFileExists{revtex4-2.cls}{%
  \apsclasstrue
  \documentclass[aps,prd,reprint,nofootinbib,superscriptaddress,longbibliography]{revtex4-2}%
}{%
  \apsclassfalse
  \documentclass[10pt,twocolumn,letterpaper]{article}%
  \usepackage[letterpaper,margin=0.70in,columnsep=0.25in]{geometry}
  \setlength{\parindent}{1em}
  \setlength{\parskip}{0pt}
  \newenvironment{ruledtabular}{\small}{}
  \newenvironment{acknowledgments}{\section*{Acknowledgments}}{}

}
\makeatletter
\ifapsclass\else

  \renewcommand\thesection{\Roman{section}}

  \let\oldappendix\appendix
  \renewcommand\appendix{\oldappendix\renewcommand\thesection{\Alph{section}}\setcounter{equation}{0}\numberwithin{equation}{section}}
  \renewcommand\section{\@startsection{section}{1}{\z@}{2.5ex plus .5ex minus .3ex}{1.0ex plus .2ex}{\centering\normalfont\normalsize\bfseries}}
  \renewcommand\subsection{\@startsection{subsection}{2}{\z@}{2.0ex plus .4ex minus .2ex}{.7ex plus .2ex}{\centering\normalfont\normalsize\bfseries}}
  \renewcommand\paragraph{\@startsection{paragraph}{4}{\z@}{1.1ex plus .2ex}{-0.5em}{\normalfont\normalsize\itshape}}

\fi
\makeatother
\usepackage{amsmath,amssymb,amsthm,mathtools,bm,xcolor}
\ifapsclass\else
  \usepackage{booktabs,longtable,array}
\fi
\usepackage[colorlinks=true,linkcolor=blue,citecolor=blue,urlcolor=blue]{hyperref}
\hypersetup{pdftitle={Boundedness from below in the complex Weinberg three-Higgs-doublet model},pdfauthor={Fayez Abu-Ajamieh and Iyad Mahmoud}}
\newcommand{\Tr}{\operatorname{Tr}}
\newcommand{\Rea}{\operatorname{Re}}
\newcommand{\Ima}{\operatorname{Im}}
\newcommand{\adj}{\operatorname{adj}}
\newcommand{\Res}{\operatorname{Res}}
\newcommand{\one}{\bm{1}}
\newcommand{\Dcal}{\mathcal D}
\newcommand{\Ecal}{\mathcal E}

\newcommand{\paperabstract}{%
We derive necessary and sufficient bounded-from-below (BFB) conditions for the quartic potential of the $\mathbb Z_2\times\mathbb Z_2$-symmetric three-Higgs-doublet model (3HDM) with complex quartic couplings. To this end, we study the stationary points of the potential for both neutral and charge-breaking Higgs field configurations. We show that, for generic couplings, the problem reduces to 18 configurations for which the stationary equations are linear in the squared magnitudes of the doublets, and to two sets of coupled polynomial equations for the remaining relative phases, each with at most six solutions. Thus, at most 30 candidates for the minimum of the quartic potential need to be examined. We also show how the conditions can be extended to special values of the couplings, for which the stationary equations become singular, by adding and subtracting a positive auxiliary quartic potential. This allows us to distinguish a strictly positive potential from a nonnegative one with flat directions and from a potential that is unbounded from below. We illustrate the conditions with examples for which charge-breaking directions are essential, and make the exact rational-input implementation and selected comparisons with StableWein available.}
\begin{document}
\ifapsclass
\title{Boundedness from below in the complex Weinberg three-Higgs-doublet model}
\author{Fayez Abu-Ajamieh}
\email{fayezabuajamieh@gmail.com}
\affiliation{(Formerly): The Indian Institute of Science, Bangalore, India}
\author{Iyad Abu-Ajamieh}
\email{iyad_ma@yahoo.com}
\affiliation{Amman, Jordan}
\date{December 21, 2026}
\begin{abstract}\paperabstract\end{abstract}
\maketitle
\else
\twocolumn[
\begin{center}
{\Large\bfseries Boundedness from below in the complex Weinberg three-Higgs-doublet model\par}
\vspace{0.8em}
{\large Fayez Abu-Ajamieh\textsuperscript{1,*} and Iyad Abu-Ajamieh\textsuperscript{2,\ensuremath{\dagger}}\par}
\vspace{0.4em}
{\small\textsuperscript{1}(Formerly): The Indian Institute of Science, Bangalore, India\par
\textsuperscript{2}Amman, Jordan\par
\textsuperscript{*}\texttt{fayezabuajamieh@gmail.com}\quad
\textsuperscript{\ensuremath{\dagger}}\texttt{iyad\_ma@yahoo.com}\par}
\vspace{0.7em}
\begin{minipage}{0.91\textwidth}\small\paperabstract\end{minipage}
\end{center}
\vspace{1em}]
\fi

\section{Introduction}
\label{sec:intro}

One of the basic requirements of any extension of the Standard Model (SM) Higgs sector is that the scalar potential be bounded from below (BFB). The reason is that finding a physically acceptable minimum at the electroweak scale does not preclude the existence of directions in field space along which the potential decreases indefinitely. At large field values, it is the quartic part of a renormalizable scalar potential that determines its sign, provided that the quartic does not vanish along a field direction. Whereas imposing positivity on the quartic potential in the SM translates into a condition on a single coupling, doing so in models with several Higgs doublets is considerably more involved. In the latter case, we also need to vary the relative phases and orientations of the doublets.

Note that although we require the electroweak vacuum to preserve electromagnetic $U(1)$, we cannot restrict the BFB analysis to neutral field configurations. Indeed, a potential that is positive definite for the neutral fields can be unbounded from below in the charge-breaking directions, as discussed in Refs.~\cite{Faro,IvanovVazao}. Another complication arises in a three-Higgs-doublet model (3HDM): the three scalar products between the doublets cannot be varied independently, as the doublets have only two complex components. Thus, in determining the BFB conditions, we must account for both the charge-breaking configurations and the relations among the scalar products. The bilinear formalism of the general 3HDM~\cite{Maniatis} is particularly useful for this purpose.

In a recent study~\cite{RealWeinberg}, one of us derived necessary and sufficient BFB conditions for the quartic potential of the $\mathbb Z_2\times\mathbb Z_2$-symmetric Weinberg 3HDM~\cite{Weinberg} with real quartic couplings. In this paper, we seek to extend that analysis to the case in which the three phase-dependent quartic couplings are complex. Although two of their phases can be eliminated by rephasing the doublets, in general the phase of their product cannot. This is why the real-coupling result cannot simply be applied to the general complex Weinberg potential.

Several approaches to the BFB problem have been developed in the literature. In particular, the use of copositivity and tensor eigenvalues to study the stability of scalar potentials was discussed in Ref.~\cite{Kannike}, while Ref.~\cite{Algorithmic} developed algebraic methods that can, in principle, be applied to general scalar potentials. For symmetry-constrained 3HDMs, Ref.~\cite{Boto} derived useful sufficient conditions, and Ref.~\cite{Buskin} derived necessary and sufficient conditions for the neutral directions of the $A_4$-symmetric potential. See also Ref.~\cite{IvanovVazao} for a discussion of the limitations of neutral-field conditions. More recently, conditions for the $\Delta(54)$-symmetric 3HDM were proposed and tested numerically in Ref.~\cite{Delta54}. The CP properties of the Weinberg potential were studied in Ref.~\cite{Ogreid}. Another study of direct relevance to our work is StableWein~\cite{StableWein}, which allows for complex Weinberg couplings and combines necessary conditions, numerical minimization and machine learning. Here, our objective is to exploit the form of the Weinberg potential to obtain an exact finite procedure for arbitrary values of its quartic couplings.

Our strategy is as follows. We first express the quartic potential in terms of the scalar products of the Higgs doublets. The resulting $3\times3$ Gram matrix has rank one for neutral field configurations and rank two for charge-breaking ones. For neutral fields, we find that the conditions for stationarity with respect to the relative phases determine the ratios of the squared magnitudes of the three doublets. We obtain analogous relations for the charge-breaking configurations by making use of the null eigenvector of the Gram matrix. As we show below, these relations reduce the calculation to a set of linear systems and two pairs of polynomial equations for the phases. The main advantage of this approach is that it gives a finite number of candidates for the minimum without requiring us to invert the matrix of couplings multiplying the squared doublet magnitudes.

The above procedure, however, requires some care: for certain choices of the couplings, the equations used in the above procedure can become singular, or have infinitely many solutions. Such choices must not be excluded from the BFB conditions. To deal with them, we introduce an auxiliary quartic potential that is strictly positive in all field directions, and study the original potential with a small positive and negative multiple of the auxiliary potential added to it. We show how to determine the size of this multiple algebraically, so that the signs of the two minima suffice to determine the sign of the original quartic minimum, even when it is exactly zero.

Throughout this paper we consider the quartic part of the potential of the $\mathbb Z_2\times\mathbb Z_2$ model, not the unrestricted 3HDM. A strictly positive quartic guarantees BFB of the renormalizable potential irrespective of the quadratic terms, whereas a negative quartic direction precludes BFB. When the quartic is nonnegative but has flat directions, a separate analysis of the full potential is required. The BFB criterion for the quartic is valid for arbitrary real and imaginary parts of the couplings; the accompanying code implements exact rational inputs.

The paper is organized as follows: In Sec.~\ref{sec:domain}, we introduce the potential and derive the stationary equations. In Sec.~\ref{sec:stationary}, we classify the neutral and charge-breaking configurations and derive the equations for their relative magnitudes and phases. We solve the phase equations in Sec.~\ref{sec:sextic} and extend the conditions to all quartic couplings in Sec.~\ref{sec:exceptional}. In Sec.~\ref{sec:examples}, we present analytical examples, and in Sec.~\ref{sec:validation}, we discuss the implementation and comparisons with StableWein. We conclude in Sec.~\ref{sec:conclusions}. Details of the algebraic calculation and its verification are relegated to the appendices.

\section{The complex Weinberg model}
\label{sec:domain}
Let us denote the three complex scalar doublets, which have the same hypercharge, by $\Phi_i$ ($i=1,2,3$). As the quartic potential depends only on their gauge-invariant bilinears, it is convenient to introduce the $2\times3$ matrix $X=(\Phi_1\ \Phi_2\ \Phi_3)$ and define
\begin{equation}
K=X^\dagger X,\qquad r_i=K_{ii},\qquad \Ecal=\{(12),(23),(31)\}.
\end{equation}
where $r_i=\Phi_i^\dagger\Phi_i$ is the squared magnitude of the $i$th doublet, $K_{ij}=\Phi_i^\dagger\Phi_j$ is a field bilinear, and $\Ecal$ specifies the order of the three pairs of doublets. We use $e=(ij)$ as a shorthand for a pair in this order. With the $\mathbb Z_2\times\mathbb Z_2$ symmetry, the quartic potential can be written as
\begin{align}
V_p(K)={}&\frac12\sum_{i=1}^3a_i r_i^2
+\sum_{e=(ij)\in\Ecal}\bigl[b_e r_i r_j+c_e|K_{ij}|^2\nonumber\\
&+\Rea(d_e K_{ij}^2)\bigr].
\label{eq:potential}
\end{align}
where $a_i,b_e,c_e$ are real and $d_e$ may be complex. Thus, the potential depends on fifteen real parameters before making use of the rephasing freedom. We denote this set of parameters collectively by $p$. Since $K_{ji}=\overline{K_{ij}}$, the same interaction would be obtained by using $d_{ji}=\overline{d_{ij}}$ if the order of the pair of doublets is reversed. We also define the real symmetric matrix $A$ by $A_{ii}=a_i$ and $A_{ij}=b_{ij}$ for $i\ne j$, where $b_{ji}=b_{ij}$ (and similarly $c_{ji}=c_{ij}$).

The advantage of working in terms of $K$ is that it is invariant under common electroweak gauge transformations, while it retains the relative orientation of the doublets. By construction, $K$ is Hermitian and positive semidefinite, with rank at most two (since $X$ has only two rows). Conversely, any $3\times3$ Hermitian positive semidefinite matrix of rank at most two can be written as $X^\dagger X$ for a matrix $X$ of precisely this size. Hence the rank and positivity conditions on $K$ are necessary and sufficient for it to describe three physical Higgs doublets.

Recall that to study the sign of the quartic potential we only need to vary the directions in field space, as its value at an arbitrary field magnitude follows from homogeneity. We can therefore impose $\sum_i r_i=1$, and define the set of allowed normalized bilinears $\Dcal$ and the minimum of the quartic potential $m(p)$ as

\begin{align}
\Dcal&=\{K=K^\dagger\succeq0:\Tr K=1,\ \operatorname{rank}K\le2\},\nonumber\\
m(p)&=\min_{K\in\Dcal}V_p(K).
\label{eq:domain}
\end{align}
Indeed, for arbitrary nonzero fields, let $S=\Tr K>0$. Then $V_p(K)=S^2V_p(K/S)$, so that the normalization does not change the sign of the potential. As $\Dcal$ is closed and bounded, the minimum exists; $m(p)>0$, $m(p)=0$ and $m(p)<0$ correspond to strict positivity, nonnegativity with a flat direction, and instability, respectively.

For neutral fields all the doublets can be brought to the form $\Phi_i=(0,\varphi_i)^T$ by a common gauge rotation, and the rank of $K$ is one. On the other hand, when $K$ has rank two, no such common rotation exists, and the configuration breaks electromagnetic $U(1)$. Note that a positive semidefinite matrix of rank three would describe three independent weak-isospin orientations, which is impossible for Higgs doublets. This is why the rank restriction in Eq.~\eqref{eq:domain} is essential.

Before deriving the stationary equations, let us examine the phases of the three couplings $d_e$. Under a doublet rephasing $\Phi_i\mapsto e^{i\alpha_i}\Phi_i$, the same potential is obtained by transforming
\begin{equation}
d_{ij}\mapsto d_{ij}e^{-2i(\alpha_j-\alpha_i)}.
\end{equation}
The phases cancel in the product $d_{12}d_{23}d_{31}$. For three nonzero coefficients, two phases can therefore be removed, leaving the argument of this product as the remaining invariant phase. We introduce
\begin{equation}
I_d=\Ima(d_{12}d_{23}d_{31}),\qquad
\Delta_e=c_e^2-|d_e|^2.
\label{eq:regular-basic}
\end{equation}
which will enter the stationary reduction. A nonzero $I_d$ means that diagonal rephasings cannot make all three $d_e$ real. This is the property needed below; it should not be confused with a complete CP test when an enhanced symmetry permits more general transformations.

\subsection{Stationarity in the Higgs fields}

In order to determine $m(p)$, we first need to find the stationary points of the normalized potential. One might be tempted to vary the nine real components of $K$ independently and impose $\det K=0$ with a Lagrange multiplier. However, the derivative of the determinant vanishes at rank one. Thus, this procedure does not give the appropriate stationary conditions for neutral configurations. Instead, we vary the twelve real components of $X$ subject to $\Tr(X^\dagger X)=1$. This constraint is nonsingular for every normalized Higgs field configuration.

For this purpose, we introduce the following linear map on Hermitian matrices (it is linear over the real numbers and self-adjoint with respect to the trace inner product):
\begin{align}
[L(K)]_{ii}&=(Ar)_i,\nonumber\\
[L(K)]_{ij}&=c_{ij}K_{ij}+\overline{d_{ij}}\,\overline{K_{ij}},
\quad (ij)\in\Ecal,\nonumber\\
[L(K)]_{ji}&=\overline{[L(K)]_{ij}}.
\label{eq:L}
\end{align}
The first off-diagonal assignment applies only to the ordered pairs in $\Ecal$ and the last determines their transposed entries. Equivalently one can specify the upper triangle ($i<j$), using $d_{13}=\overline{d_{31}}$, and define the lower triangle by Hermitian conjugation. To see why we have defined $L(K)$ in this manner, notice that we can write the potential and its variation as
\begin{equation}
V_p=\frac12\Tr[KL(K)],\qquad dV_p=\Tr[L(K)dK].
\end{equation}
Using $dK=dX^\dagger X+X^\dagger dX$ and a Lagrange multiplier to impose the normalization, variation with respect to $X$ gives
\begin{equation}
XL(K)=\mu X,\qquad \mu=2V_p.
\label{eq:fieldstationary}
\end{equation}
The second relation follows by multiplying the first by $X^\dagger$ from the left and taking the trace. Thus the value of the quartic at a stationary point is simply $\mu/2$. It is worth emphasizing that Eq.~\eqref{eq:fieldstationary} holds for both neutral and charge-breaking fields, since it was derived by varying the doublets themselves.

In the charge-breaking case, $K$ has rank two and hence has a unique null eigenvector up to normalization and an overall phase. Let $n$ be this vector, normalized such that $n^\dagger n=1$. From Eq.~\eqref{eq:fieldstationary}, the columns of $L(K)-\mu I$ are annihilated by $X$, and therefore by $K$. As $L(K)-\mu I$ is Hermitian, it follows that it is a real multiple of $nn^\dagger$:
\begin{equation}
L(K)=\mu I+\nu nn^\dagger,\qquad Kn=0,\qquad \nu\in\mathbb R.
\label{eq:kernel}
\end{equation}
The parameter $\nu$ is not constrained to be positive. Now, taking the off-diagonal elements of Eq.~\eqref{eq:kernel} and their complex conjugates, we obtain two linear equations for $K_{ij}$ and $\overline{K_{ij}}$, whose determinant is $\Delta_{ij}$ as defined in Eq.~\eqref{eq:regular-basic}. For $\Delta_e\ne0$ for all three pairs, these give
\begin{equation}
K_{ij}=\frac{\nu}{\Delta_{ij}}
\left(c_{ij}n_i\overline n_j-\overline d_{ij}\,\overline n_i n_j\right).
\label{eq:overlap}
\end{equation}
In other words, the field bilinears can be expressed in terms of the components of the null eigenvector. Note that we have not imposed $\det A\ne0$. The only inversion was that of the two-dimensional system for each complex bilinear. We deal with the cases $\Delta_e=0$ in Sec.~\ref{sec:exceptional}.

\section{Classification of the stationary configurations}
\label{sec:stationary}

Having derived the stationary equations, let us explain how we classify their solutions before we proceed with the calculation. In the neutral case, the doublets are parallel, and hence their relative orientations are fixed. The remaining possibilities are distinguished by the number of nonvanishing doublets (one, two or three). In the charge-breaking case, it is more convenient to classify the configurations by the number of nonzero components of the null eigenvector $n$ of $K$. Equation~\eqref{eq:overlap} then determines which field bilinears vanish. Note that a zero component of $n$ does not in general imply a vanishing Higgs doublet. Throughout the analysis, configurations related by sign changes of the Higgs doublets under the $\mathbb Z_2\times\mathbb Z_2$ symmetry need not be counted separately, since they give the same value of the potential.

As we show in this section, the configurations with fewer than three nonvanishing doublets in the neutral case, or fewer than three nonzero components of $n$ in the charge-breaking case, are particularly simple. Their potential reduces to a quadratic function of the $r_i$ with fixed relative orientations and stationary phases. This gives 18 candidates from linear systems, including three trivial one-doublet cases. For the remaining configurations, we first solve for the phases and then for the $r_i$. Table~\ref{tab:cases} summarizes this classification. The numbers are upper bounds for couplings for which the stationary equations are nonsingular and the phase solutions isolated as specified in Sec.~\ref{sec:P}. We refer to such couplings as regular in what follows. The conditions for regularity are only intermediate assumptions for the calculation and will be removed in Sec.~\ref{sec:exceptional}.

\begin{table*}[t]
\caption{Classification of the configurations to be examined for regular quartic couplings. The last column gives the maximum number of candidates for each class, before retaining only those that describe physical Higgs fields. The bounds for the two classes involving coupled phase equations follow from Sec.~\ref{sec:sextic}.}
\label{tab:cases}
\begin{ruledtabular}
\begin{tabular}{@{}lp{0.34\textwidth}p{0.28\textwidth}c@{}}
Sector & Higgs field configuration & Method & Candidates\\\hline
Neutral & One nonvanishing doublet & $V=a_i/2$ & 3\\
Neutral & Two nonvanishing parallel doublets & Linear system, two phase choices & 6\\
Neutral & Three nonvanishing parallel doublets & Two phase equations & $\leq6$\\
Charge breaking & Two nonvanishing orthogonal doublets & Linear system & 3\\
Charge breaking & Two parallel doublets and one orthogonal to them & Linear system, two phase choices & 6\\
Charge breaking & Null eigenvector with three nonzero components & Two phase equations & $\leq6$\\\hline
\multicolumn{3}{r}{Total maximum number of candidates} & 30
\end{tabular}
\end{ruledtabular}
\end{table*}

\subsection{Configurations reducible to linear systems}
\label{sec:sparse}

For fixed relative phases and orientations, write $V=r^TBr/2$, where $B$ is a real symmetric matrix of quartic couplings to be specified for each configuration. Let $S$ now denote the set of indices of nonzero doublets in this calculation, let $r_S$ be the corresponding subvector of $r$, and let $B_S$ be the corresponding submatrix of $B$. (This use of $S$ as a set is confined to the stationary equations below.) Since $r_i>0$ for $i\in S$, we can vary these coordinates with the constraint $\sum_{i\in S}r_i=1$. Following the normalized squared-field approach of Ref.~\cite{KannikeKubarskiMarzola}, the stationary equations take the form
\begin{equation}
B_S r_S=\mu\one_S,\qquad \one_S^T r_S=1,
\label{eq:radial}
\end{equation}
where $\one_S=(1,\ldots,1)^T$ has $|S|$ entries. Thus, instead of solving for $r_S$ using the inverse of $B_S$, we can include the normalization in the same linear system:
\begin{equation}
\underbrace{\begin{pmatrix}B_S&-\one_S\\\one_S^T&0\end{pmatrix}}_{\mathcal T(B_S)}
\begin{pmatrix}r_S\\\mu\end{pmatrix}
=\begin{pmatrix}0\\1\end{pmatrix}.
\label{eq:bordered}
\end{equation}
This has a unique solution whenever the augmented matrix $\mathcal T(B_S)$ is nonsingular, even if $B_S$ itself is singular. Multiplying Eq.~\eqref{eq:radial} by $r_S^T$ gives $V=\mu/2$. We retain a solution only if the squared magnitudes of all the assumed nonvanishing doublets are positive. If one of them vanishes, the configuration belongs to another class in Table~\ref{tab:cases}. Singular augmented matrices will be dealt with in Sec.~\ref{sec:exceptional}.

\paragraph{Neutral fields with one or two nonzero doublets.}
If only $\Phi_i$ is nonzero, normalization fixes $r_i=1$, and the value of the potential is $a_i/2$. There are three such possibilities. Now suppose only $\Phi_i$ and $\Phi_j$ are nonzero and parallel to each other. Writing $K_{ij}=\sqrt{r_i r_j}e^{i\theta_{ij}}$, the phase-dependent part of the potential is $r_i r_j\Rea(d_{ij}e^{2i\theta_{ij}})$. Variation with respect to $\theta_{ij}$ gives $\Ima(d_{ij}e^{2i\theta_{ij}})=0$. Thus the real part takes either of the values $\pm|d_{ij}|$, and the matrix in Eq.~\eqref{eq:radial} has diagonal entries $a_i,a_j$ and off-diagonal entry
\begin{equation}
B_{ij}=b_{ij}+c_{ij}+\sigma|d_{ij}|,\qquad \sigma=\pm1.
\label{eq:neutral-pair}
\end{equation}
We keep both stationary values of the phase-dependent term for completeness. Including a stationary point that is not a minimum does not affect our BFB test, since we will take the smallest value among all physical configurations examined. There are three choices of $(ij)$ and two phase choices, giving six candidates from Eq.~\eqref{eq:bordered}.

\paragraph{Charge-breaking fields with one nonzero component of $n$.}
Consider, for example, $n=(0,0,1)^T$. Then $Kn=0$ implies $r_3=0$, i.e., $\Phi_3=0$. Furthermore, Eq.~\eqref{eq:overlap} gives $K_{12}=0$, so that the remaining doublets are orthogonal to each other. Hence their potential becomes
\begin{equation}
V=\frac12(a_1r_1^2+a_2r_2^2)+b_{12}r_1r_2,\quad r_1+r_2=1.
\label{eq:orthogonal}
\end{equation}
In this case $B_S$ is the $(1,2)$ principal submatrix of $A$. There are three choices of the vanishing doublet. Note that the special case $\nu=0$ is already accounted for by these configurations: Eq.~\eqref{eq:overlap} implies that all the off-diagonal bilinears vanish, and a diagonal matrix of rank two has exactly two nonzero diagonal entries.

\paragraph{Charge-breaking fields with two nonzero components of $n$.}
Let the nonzero components be $n_i,n_j$, while $n_k=0$. From Eq.~\eqref{eq:overlap}, $K_{ik}=K_{jk}=0$. The remaining $(ij)$ block must have a zero eigenvalue since $Kn=0$; it has rank one, while $r_k>0$ is necessary for the full $K$ to have rank two. Both $r_i$ and $r_j$ are nonzero because $n_i$ and $n_j$ are nonzero. Therefore $\Phi_i$ and $\Phi_j$ are parallel to each other and $\Phi_k$ is orthogonal to both. The only phase-dependent term is the one for the parallel pair, as in the neutral case with two nonzero doublets. We therefore use $B=A$ with the sole modification of its $(ij)$ and $(ji)$ entries given by Eq.~\eqref{eq:neutral-pair}. There are three choices of the parallel pair and two phase choices, resulting in six candidates.

Adding up the configurations in this subsection gives
\begin{equation}
3+6+3+6=18.
\label{eq:eighteen}
\end{equation}
We now turn to the configurations that cannot be reduced to Eq.~\eqref{eq:bordered} before solving the phase equations.

\subsection{Neutral configurations with three nonvanishing doublets}
\label{sec:neutral}

Unlike the neutral configurations with two nonzero doublets, there are now three phase-dependent interactions but only two independent relative phases. In particular, making a phase choice that minimizes one term does not necessarily minimize the other two. Let us write the rank-one matrix $K$ as
\begin{align}
K&=\xi\xi^\dagger,\qquad \xi_i=\sqrt{r_i}e^{i\phi_i/2},\nonumber\\
(\phi_1,\phi_2,\phi_3)&=(0,x,y).
\label{eq:neutralparam}
\end{align}
Here we have removed the irrelevant common phase; the factors of $1/2$ in the exponent are convenient because the potential depends on the squares of the bilinears. We use $\xi$ rather than $n$ to distinguish this parametrization of neutral fields from the null eigenvector of a charge-breaking configuration. Let us also define
\begin{align}
(\psi_{12},\psi_{23},\psi_{31})&=(-x,x-y,y),\nonumber\\
q_e&=\Rea(d_e e^{i\psi_e}),\quad
w_e=\Ima(d_e e^{i\psi_e}).
\label{eq:qw}
\end{align}
Then $K_{ij}^2=r_ir_je^{i\psi_e}$, so the phase-dependent entries of the matrix $B$ are $B_{ij}=b_{ij}+c_{ij}+q_{ij}$, with $B_{ii}=a_i$. We can now obtain the stationary conditions for the phases by taking $\partial V/\partial x=\partial V/\partial y=0$. Since $\partial q_e/\partial\psi_e=-w_e$, the two equations are $r_1r_2w_{12}-r_2r_3w_{23}=0$ and $r_2r_3w_{23}-r_3r_1w_{31}=0$. Thus,
\begin{equation}
r_1r_2w_{12}=r_2r_3w_{23}=r_3r_1w_{31}.
\label{eq:neutralcurrents}
\end{equation}
These equalities express the stationarity of the potential with respect to the two independent phases. Dividing by $r_1r_2r_3$, which is nonzero in this case, gives
\[
\frac{w_{12}}{r_3}=\frac{w_{23}}{r_1}=\frac{w_{31}}{r_2}.
\]
For real couplings, relations of this type can be expressed using the law of sines for a triangle, as exploited in the 3HDM BFB calculations of Refs.~\cite{Faro,IvanovVazao}, and earlier in the study of spontaneous CP violation by Branco~\cite{Branco,BrancoBook}. Here the phases of $d_e$ also enter $w_e=|d_e|\sin(\psi_e+\arg d_e)$, and we use the equality directly to determine the relative doublet magnitudes.

Assume for the moment that $I_d\ne0$. With all $r_i>0$, the common value in Eq.~\eqref{eq:neutralcurrents} cannot be zero: otherwise each $d_e e^{i\psi_e}$ would be real, which, because $\sum_e\psi_e=0$, would imply that their product $d_{12}d_{23}d_{31}$ is real, in contradiction with the assumption. The relative magnitudes are therefore fixed by the three nonzero quantities $w_e$. Defining
\begin{equation}
h=(w_{23},w_{31},w_{12})^T,\qquad W=\one^Th,
\end{equation}
the normalization $\sum_i r_i=1$ gives
\begin{equation}
r=h/W.
\label{eq:neutralr}
\end{equation}
In particular, $W\ne0$ and $h_i/W>0$ are required for a physical solution with all three doublets nonvanishing. Substituting Eq.~\eqref{eq:neutralr} into Eq.~\eqref{eq:radial} and equating the three components of $Bh$ gives
\begin{align}
(Bh)_1&=(Bh)_3,\qquad (Bh)_2=(Bh)_3,\nonumber\\
\mu&=(Bh)_1/W.
\label{eq:neutraleqs}
\end{align}
These two equations depend only on the relative phases $x,y$. Once we determine the phases, the magnitudes and the value of the potential follow directly, without the need to invert $B$.

We can simplify the phase equations further. Although multiplication by $B$ seems to introduce products of two trigonometric functions, these products occur in particular combinations. To see this explicitly, consider doublet $i$ and denote the pair of the other two doublets by $o(i)$, so $o(1)=23$, $o(2)=31$ and $o(3)=12$. Let $j,k$ be the two pairs that contain doublet $i$ (in this expression $j,k$ label pairs, not doublets). As $\psi_j+\psi_k=-\psi_{o(i)}$, we have
\begin{equation}
q_j w_k+q_k w_j
=\Ima(d_jd_k e^{-i\psi_{o(i)}}).
\label{eq:cancel}
\end{equation}
For instance, the terms $q_{12}w_{31}+q_{31}w_{12}$ in $(Bh)_1$ combine into $\Ima(d_{12}d_{31}e^{-i\psi_{23}})$. Thus the combination depends linearly on the sine and cosine of just one pair phase, rather than containing terms quadratic in the trigonometric functions. Introducing the real symmetric matrix $C_0$ with zero diagonal and off-diagonal entries $c_e$, we can express the vector $Bh$ as
\begin{equation}
\ell_N=(A+C_0)h+E,\qquad
E_i=\Ima(d_jd_k e^{-i\psi_{o(i)}}).
\label{eq:neutralm}
\end{equation}
Each of its components is therefore a linear combination of the sines and cosines of the three pair phases. This observation will allow us to solve the phase equations algebraically in Sec.~\ref{sec:sextic}.

\subsection{Charge-breaking configurations with three nonzero components of \texorpdfstring{$n$}{n}}
\label{sec:charged}

We now seek an analogous simplification for the charge-breaking configurations, for which $K$ has rank two. The difficulty here is that the doublets themselves are not all parallel. However, we can use Eq.~\eqref{eq:overlap} to derive equations in terms of the single null eigenvector $n$. In particular, write $n_i=\sqrt{s_i}e^{i\phi_i/2}$, where $s_i=|n_i|^2>0$, $\sum_i s_i=1$, and choose the phases as in Eq.~\eqref{eq:neutralparam}. Dividing $(Kn)_i=0$ by $n_i$ gives
\begin{equation}
r_i+\nu\sum_{j\ne i}s_j\frac{c_{ij}-\overline d_{ij}e^{i(\phi_j-\phi_i)}}{\Delta_{ij}}=0.
\label{eq:kncomponents}
\end{equation}
Here, summation over reversed pairs uses $d_{ji}=\overline d_{ij}$. In this case $\nu\ne0$, since otherwise Eq.~\eqref{eq:overlap} would make $K$ diagonal with a null eigenvector having only one nonzero component. Let us define
\begin{align}
\widetilde d_e&=-d_e/\Delta_e,\nonumber\\
M_{ii}&=0,\qquad M_{ij}=\frac{c_{ij}-q_{ij}}{\Delta_{ij}}.
\label{eq:M}
\end{align}
Taking the imaginary parts of Eq.~\eqref{eq:kncomponents} and multiplying the $i$th equation by $s_i$, we obtain precisely the same equalities as Eq.~\eqref{eq:neutralcurrents}, but with $r_i$ replaced by $s_i$ and $d_e$ replaced by $\widetilde d_e$. The product of the latter has nonzero imaginary part for $I_d\ne0$ and nonzero $\Delta_e$, since the $\Delta_e$ are real. Hence, defining
\begin{align}
\widetilde w_e&=\Ima(\widetilde d_e e^{i\psi_e}),\nonumber\\
h&=(\widetilde w_{23},\widetilde w_{31},\widetilde w_{12})^T,\qquad W=\one^Th,
\end{align}
we obtain $s=h/W$, just as in Eq.~\eqref{eq:neutralr}.

Note, however, that $s_i$ are not the squared magnitudes $r_i$ of the Higgs doublets. To determine the latter, we introduce $z=\nu s$. Taking the real parts of Eq.~\eqref{eq:kncomponents}, together with the diagonal elements of Eq.~\eqref{eq:kernel} and the normalization of the doublets, we find
\begin{equation}
r+Mz=0,\qquad Ar=\mu\one+z,\qquad \one^Tr=1.
\label{eq:chargedlinear}
\end{equation}
Putting $k=Mh$ and $C=\one^Tk$, the first equality gives $r=-\nu k/W$, and the normalization gives $\nu=-W/C$. Thus,
\begin{equation}
r=\frac{k}{C},\quad z=-\frac{h}{C},\quad
s=\frac{h}{W},\quad \nu=-\frac{W}{C}.
\label{eq:chargedreconstruction}
\end{equation}
Substituting these relations into the second equation in Eq.~\eqref{eq:chargedlinear} gives the remaining two equations for the phases,
\begin{align}
(Ak+h)_1&=(Ak+h)_3,\qquad (Ak+h)_2=(Ak+h)_3,\nonumber\\
\mu&=\frac{(Ak+h)_1}{C}.
\label{eq:chargedeqs}
\end{align}
As in the neutral case, the terms quadratic in the trigonometric functions in $k=Mh$ combine using Eq.~\eqref{eq:cancel}, with the transformed couplings where appropriate (see Appendix~\ref{app:rows}). Hence $Ak+h$ is also linear in the sines and cosines of the three pair phases. Note that neither $A$ nor $M$ has to be inverted.

There is one further step to perform in the charge-breaking case. In addition to requiring $W,C\ne0$, $\widetilde w_e\ne0$, $s_i>0$ and $r_i>0$, we have to check that the reconstructed $K$ actually describes three Higgs doublets. For this purpose, recall that it is Hermitian, has trace one and satisfies $Kn=0$. Let $\lambda_1,\lambda_2$ be its two possibly nonzero eigenvalues. Since their sum is one, both are nonnegative if and only if their product is nonnegative, and $2\lambda_1\lambda_2=1-\Tr K^2$. Thus, the necessary and sufficient condition for the reconstructed $K$ to be positive semidefinite is
\begin{equation}
K\succeq0\quad\Longleftrightarrow\quad \Tr K^2\le1.
\label{eq:PSD}
\end{equation}
Using Eq.~\eqref{eq:overlap}, the trace can be expressed as
\begin{equation}
\Tr K^2=\sum_i r_i^2+
2\sum_{e=(ij)}\frac{z_i z_j}{\Delta_e^2}
\left(c_e^2+|d_e|^2-2c_e q_e\right).
\label{eq:trace2}
\end{equation}
The equality in Eq.~\eqref{eq:PSD} describes a rank-one limit, which can already be accounted for in the neutral configurations. It is harmless to keep it again, as it is a physical configuration. In contrast, dropping this inequality could introduce an indefinite Gram matrix with no corresponding Higgs field configuration, and hence give spurious BFB conditions.

\section{Solving the phase equations}
\label{sec:sextic}

In the preceding section, we showed that the remaining neutral and charge-breaking configurations can be determined by solving two equations for the relative phases $x,y$. It is not sufficient, however, to find some of the stationary points numerically: to establish BFB we have to ensure that we have not missed a solution at which the quartic is negative. We therefore reduce the equations to polynomials so that all their real solutions can be determined.

To this end, we introduce $u=\tan(x/2)$, $v=\tan(y/2)$ and use the trigonometric identities $\sin x=2u/(1+u^2)$ and $\cos x=(1-u^2)/(1+u^2)$ (and similarly for $y$). Let $D=(1+u^2)(1+v^2)$, which is strictly positive for real finite $u,v$. The numerators of the cosines and sines of $(-x,x-y,y)$, with common denominator $D$, are
\begin{align}
\mathcal C={}&\bigl((1-u^2)(1+v^2),\nonumber\\
& (1-u^2)(1-v^2)+4uv,\ (1-v^2)(1+u^2)\bigr),\nonumber\\
\mathcal S={}&\bigl(-2u(1+v^2),\nonumber\\
&2u(1-v^2)-2v(1-u^2),\ 2v(1+u^2)\bigr).
\label{eq:CS}
\end{align}
The phase equations now become particularly simple. Recall that Eq.~\eqref{eq:neutraleqs} requires the three components of $\ell_N$ to be equal, and Eq.~\eqref{eq:chargedeqs} requires the same for $Ak+h$. Multiplying the neutral expression by $D$, and the charge-breaking one by $D\prod_e\Delta_e$ to clear the coupling denominators as well, we denote the resulting polynomial vectors by $m_N(u,v)$ and $m_C(u,v)$, respectively. In either case, each component is of degree at most two in $u$ and at most two in $v$. Therefore, we need to solve
\begin{equation}
F_\sigma\equiv m_{\sigma1}-m_{\sigma3}=0,\quad
G_\sigma\equiv m_{\sigma2}-m_{\sigma3}=0,
\label{eq:FG}
\end{equation}
where $\sigma=N,C$ for the neutral and charge-breaking cases, respectively. The explicit expressions are given in Appendix~\ref{app:rows}. The degrees of their coefficients, as homogeneous polynomials in the original quartic couplings, are two and five for the neutral and charge-breaking cases, respectively. These degrees will be useful for extending the conditions to exceptional couplings in Sec.~\ref{sec:exceptional}.

We wish to reduce the two coupled equations in Eq.~\eqref{eq:FG} to a single polynomial in one variable, say $u$. To do this, we use the resultant: a polynomial expression in the coefficients of two polynomials that vanishes if the polynomials have a common root. For example, for two quadratic polynomials in $v$,
\begin{equation}
f=av^2+bv+c,\qquad g=dv^2+ev+f_0,
\end{equation}
the resultant is the determinant of their $4\times4$ Sylvester matrix. Explicitly, it is
\begin{equation}
\mathcal R_{22,v}(f,g)=(af_0-cd)^2-(ae-bd)(bf_0-ce).
\label{eq:res22}
\end{equation}
In our case we use $f=F_\sigma$, $g=G_\sigma$, so $a,b,c,d,e,f_0$ in this expression are themselves polynomials in $u$. A common solution of the two phase equations must consequently give a zero of $\mathcal R_{22,v}$.

Since these six coefficients are quadratic in $u$ at most, the resultant has degree at most eight in $u$. There is a further simplification, however: inspection of Eq.~\eqref{eq:CS} shows that all the trigonometric numerators vanish simultaneously at
\begin{equation}
(u,v)=(i,i),\qquad (u,v)=(-i,-i).
\label{eq:basepoints}
\end{equation}
Thus $F_\sigma$ and $G_\sigma$ vanish at these two points for any values of the couplings. These are not physical solutions (the phases require real $u,v$), but they guarantee the factor $1+u^2$ in the resultant. Removing it, we obtain
\begin{equation}
R_\sigma(u)=\frac{\mathcal R_{22,v}(F_\sigma,G_\sigma)}{1+u^2},
\label{eq:sextic}
\end{equation}
which has degree at most six. No real solution is lost by this division. In the regular case, the two equations have no common curve of solutions. More precisely, two polynomials quadratic in each variable have at most eight isolated common solutions, counted with multiplicity in the product of the two complex projective lines (where each variable may also take its point at infinity). The two fixed nonphysical solutions above account for at least two, so that at most six isolated solutions remain in each sector. The absence of common curves and solutions at infinity will be ensured below in Sec.~\ref{sec:P}.

For every real root of Eq.~\eqref{eq:sextic}, we still need to find all the corresponding real values of $v$ that solve both equations in Eq.~\eqref{eq:FG} (a zero of the resultant need not be a physical phase solution). We then determine $r_i$ for neutral fields from Eq.~\eqref{eq:neutralr}, and $r_i$ and $s_i$ for charge-breaking fields from Eq.~\eqref{eq:chargedreconstruction}. Solutions for which a normalization denominator vanishes, a required squared magnitude is nonpositive, or the bilinears fail Eq.~\eqref{eq:PSD} are discarded. Note that the phase values $x=\pi$ or $y=\pi$ correspond to infinite tangent coordinates. They have to be accounted for separately, unless the couplings obey the conditions that exclude them in Sec.~\ref{sec:P}. The implementation determines the real polynomial roots and the second coordinates using exact algebraic arithmetic, retaining all distinct solutions even when a root is repeated. Further details of this calculation are given in Appendix~\ref{app:roots}.

\subsection{The BFB conditions for regular couplings}
\label{sec:regularcriterion}
We are now in a position to state the criterion for the case in which all the intermediate systems are regular. From Table~\ref{tab:cases}, we see that at most 18 candidates are obtained by solving the linear systems, whereas Eqs.~\eqref{eq:FG}--\eqref{eq:sextic} provide at most six additional neutral and six additional charge-breaking candidates. Each candidate that passes the conditions on the doublet magnitudes and bilinears corresponds to a physical normalized configuration; its potential is $\mu/2$. The condition for quartic nonnegativity is that every such value be nonnegative. For strict positivity they must all be strictly positive.

To see that these conditions are also sufficient, recall that a minimum exists on the set in Eq.~\eqref{eq:domain} and must satisfy Eq.~\eqref{eq:fieldstationary}. If it is neutral, it either has one or two nonvanishing doublets (Sec.~\ref{sec:sparse}), or has three, in which case the phase relation in Eq.~\eqref{eq:neutralcurrents} has a nonzero common value when $I_d\ne0$ (Sec.~\ref{sec:neutral}). If it is charge breaking, its null eigenvector has one, two or three nonzero components. The first two cases are included in Sec.~\ref{sec:sparse}. The last case necessarily has $\nu\ne0$, as otherwise Eq.~\eqref{eq:overlap} would make $K$ diagonal, and is therefore included in Sec.~\ref{sec:charged}. So the list contains a global minimum. Conversely, no physical candidate can give a value smaller than that minimum. In particular, if $P(p)\ne0$ with $P$ defined below, we have
\begin{equation}
m(p)=\min_{\text{physical candidates}}\frac{\mu}{2}.
\label{eq:regularmin}
\end{equation}
Thus our calculation for generic couplings is reduced to at most $18+6+6=30$ candidates. No condition on the invertibility of the full matrix $A$ has been imposed.

\section{Extending the criterion to all quartic couplings}
\label{sec:exceptional}

So far we have made certain assumptions about the couplings in order to reduce the BFB problem to a finite number of stationary configurations. For example, we have assumed that $I_d$ and $\Delta_e$ are nonzero. However, there is no physical reason to impose these conditions on the Weinberg potential. Indeed, some of the examples discussed in Sec.~\ref{sec:examples} lie precisely on the surfaces $\Delta_e=0$. In this section, we show how to obtain the quartic BFB conditions without these assumptions.

Our strategy is to replace the original potential $V_p$ temporarily by $V_{p+tq}=V_p+tV_q$, where $t$ is a real parameter and $V_q$ is a suitably chosen auxiliary quartic. There are two requirements on $V_q$. First, for small enough $t\ne0$, the deformed potential should have a finite list of stationary configurations of the type discussed above. Second, $V_q$ should be strictly positive, so that the minimum increases strictly with $t$. If we can determine an interval around $t=0$ within which the minimum can vanish only at $t=0$, then we can deduce the sign of $m(p)$ from the two deformed potentials evaluated at the endpoints. Let us first identify how to ensure the former requirement, and then show how to determine the interval.

\subsection{Conditions for the finite stationary-point calculation}
\label{sec:P}

Besides $I_d\ne0$ and $\Delta_e\ne0$, we need to ensure that the solutions of the phase equations are isolated, that they have finite tangent coordinates, and that the linear systems in Eq.~\eqref{eq:bordered} are nonsingular. We can express sufficient conditions for all these requirements as nonvanishing polynomials in the quartic couplings.

\paragraph{Phase equations.}
For each sector $\sigma=N,C$, require the following four resultants to be nonzero:
\begin{align}
&\mathcal R_{22,v}(F_\sigma(0,v),G_\sigma(0,v)),\nonumber\\
&\mathcal R_{22,u}(F_\sigma(u,0),G_\sigma(u,0)),
\label{eq:phasezero}\\
&\mathcal R_{22,v}([u^2]F_\sigma,[u^2]G_\sigma),\nonumber\\
&\mathcal R_{22,u}([v^2]F_\sigma,[v^2]G_\sigma).
\label{eq:phaseobstructions}
\end{align}
Here $[u^2]F_\sigma$ denotes the coefficient of $u^2$ in $F_\sigma$, which is a polynomial in $v$, and likewise for the other leading coefficients. The first two resultants exclude solutions at $u=0$ and $v=0$, whereas the last two exclude solutions at $u=\infty$ and $v=\infty$. Why is this useful? If $F_\sigma$ and $G_\sigma$ had a common curve of solutions, this curve would either project onto the entire first projective line (and hence intersect $u=0$), or have a fixed $u$ coordinate (and hence intersect $v=0$). At least one of the first two resultants would then vanish. We evaluate all the resultants at fixed degree two as in Eq.~\eqref{eq:res22}, also when setting one variable to zero lowers the degree; this accounts for roots at infinity of the homogenized polynomials. Equations~\eqref{eq:phasezero} and~\eqref{eq:phaseobstructions} therefore suffice to exclude continuous solution families and phase-coordinate endpoints for the regular calculation.

\paragraph{Linear systems.}
In the configurations discussed in Sec.~\ref{sec:sparse}, the $r_i$ are determined by Eq.~\eqref{eq:bordered}. For two nonzero orthogonal doublets the determinant of $\mathcal T(B_S)$ is $a_i+a_j-2b_e$. For two parallel doublets the same expression contains $b_e+c_e\pm|d_e|$ instead of $b_e$. Requiring neither determinant for the parallel case to vanish is equivalent to
\begin{equation}
[a_i+a_j-2(b_e+c_e)]^2-4|d_e|^2\ne0.
\label{eq:neutraldet}
\end{equation}
Now consider three nonzero doublets, two parallel to each other and the third orthogonal to them. Define $B_e(X)$ to be the $3\times3$ matrix $A$ with the $(ij)$ and $(ji)$ entries of the parallel pair replaced by $b_e+c_e+X$, with $X=\pm|d_e|$ in this paragraph. Its augmented determinant can be written as
\begin{equation}
J_e(X)\equiv\det\mathcal T(B_e(X))=\one^T\adj(B_e(X))\one,
\label{eq:Je}
\end{equation}
where $\adj$ denotes the adjugate matrix. As this is at most quadratic in $X$, we can use $X^2=|d_e|^2$ to write it as $j_{e0}+j_{e1}X$, where both coefficients are polynomials in the quartic couplings. Therefore the condition for nonsingularity for both phase choices is
\begin{equation}
J_e(|d_e|)J_e(-|d_e|)=j_{e0}^2-|d_e|^2j_{e1}^2\ne0.
\label{eq:splitdet}
\end{equation}

\paragraph{The auxiliary potential.}
We now collect all the above conditions into a single polynomial $P(p)$ by taking the product of the relevant factors. There is one factor $I_d$ of degree three, three $\Delta_e$ of degree two, four phase resultants of degree eight for the neutral sector and four of degree twenty for the charge-breaking sector, and three determinants for each of the orthogonal, parallel and three-doublet linear systems of degree one, two and four, respectively. The total number of factors and degree are therefore
\begin{align}
&1+3+4+4+3+3+3=21,\nonumber\\
\deg P&=3+3(2)+4(8)+4(20)+3(1)+3(2)+3(4)\nonumber\\
&=142.
\label{eq:Pdegree}
\end{align}
Whenever $P(p)\ne0$, the finite stationary-point calculation of Sec.~\ref{sec:regularcriterion} applies. We emphasize that $P(p)=0$ does not in itself indicate any instability.

For our deformation, we require a choice of couplings $q$ for which $P(q)\ne0$ and $V_q$ is strictly positive. Consider
\begin{align}
q:\quad a&=(5,6,7),\qquad b=(0,0,0),\nonumber\\
c&=(2,3,4),\qquad d=(1+i,2-i,-1+2i).
\label{eq:anchor}
\end{align}
In Appendix~\ref{app:anchor}, we check the nonvanishing of all 21 factors of $P$ at this point. To establish the positivity of the corresponding potential, notice that for this particular choice $c_e>|d_e|$ for all the pairs of doublets. This implies that
\begin{equation}
c_e|K_{ij}|^2+\Rea(d_eK_{ij}^2)
\ge(c_e-|d_e|)|K_{ij}|^2\ge0.
\label{eq:qangular}
\end{equation}
Since $a_i\ge5$ and $\sum_i r_i^2\ge1/3$ at $\sum_i r_i=1$, we also have
\begin{equation}
V_q(K)\ge\frac52\sum_i r_i^2\ge\frac56.
\label{eq:qlower}
\end{equation}
On the other hand, $a_i\le7$, $c_e+|d_e|\le7$ and the Cauchy--Schwarz inequality $|K_{ij}|^2\le r_i r_j$ give
\begin{equation}
V_q(K)\le\frac72\left(\sum_i r_i\right)^2=\frac72.
\label{eq:qupper}
\end{equation}
Consequently,
\begin{equation}
\frac56\le V_q(K)\le\frac72,\qquad K\in\Dcal.
\label{eq:anchorbounds}
\end{equation}
Thus, regardless of the Higgs field direction, adding a positive multiple of this auxiliary potential increases the normalized quartic, whereas subtracting it decreases the quartic.

\subsection{Conditions for a vanishing quartic minimum}
\label{sec:H}

Note that $P(p)\ne0$ is not by itself sufficient for our purposes, since a potential with isolated stationary configurations can still have a vanishing minimum. If we want to deduce the sign of the minimum from the deformed potentials, we must also prevent the minimum from passing through zero anywhere between each endpoint and the original parameters. We therefore seek a homogeneous polynomial $H(p)$ in the quartic couplings with the property
\begin{equation}
m(p)=0\quad\Longrightarrow\quad H(p)=0.
\label{eq:Himplication}
\end{equation}
The converse need not hold: all we require is that $H(p)\ne0$ guarantees a nonzero minimum. We construct $H$ using the regular stationary equations.

\paragraph{Configurations reducible to linear systems.}
Since the stationary potential is $V=\mu/2$, a zero of the quartic at a stationary configuration of Sec.~\ref{sec:sparse} requires
\begin{equation}
B_Sr_S=0,
\label{eq:zeroBr}
\end{equation}
and $r_S\ne0$ implies $\det B_S=0$. For a single nonzero doublet this means $a_i=0$, while for two orthogonal doublets it means $a_i a_j-b_e^2=0$. For two parallel doublets, the product of the two determinants for the phase choices in Eq.~\eqref{eq:neutral-pair} is
\begin{align}
Q_e^N={}&[a_i a_j-(b_e+c_e)^2-|d_e|^2]^2\nonumber\\
&-4(b_e+c_e)^2|d_e|^2.
\label{eq:sparsezero}
\end{align}
A zero therefore requires $Q_e^N=0$. For three nonvanishing doublets, two parallel and the third orthogonal to them, we similarly reduce $\det B_e(X)$ modulo $X^2-|d_e|^2$ to $d_{e0}+d_{e1}X$. Thus the product over both signs is
\begin{equation}
Q_e^S=d_{e0}^2-|d_e|^2d_{e1}^2.
\label{eq:splitzero}
\end{equation}
Collecting these four types gives twelve factors of combined degree $3(1)+3(2)+3(4)+3(6)=39$.

\paragraph{Remaining configurations.}
For the neutral and charge-breaking configurations described in Secs.~\ref{sec:neutral} and~\ref{sec:charged}, the stationary potential is proportional to the first component of the corresponding polynomial vector $m_\sigma$ with a nonzero denominator for a physical solution of the regular equations. Thus, a zero quartic requires the simultaneous equations
\begin{equation}
F_\sigma(u,v)=G_\sigma(u,v)=m_{\sigma1}(u,v)=0.
\label{eq:threezero}
\end{equation}
Recall that eliminating $v$ between $F_\sigma$ and $G_\sigma$ gave the degree-six polynomial $R_\sigma(u)$ in Eq.~\eqref{eq:sextic}. We can similarly eliminate $v$ between $F_\sigma$ and $m_{\sigma1}$ and divide out the same factor $1+u^2$, since both expressions vanish at the two complex points in Eq.~\eqref{eq:basepoints}. For a common solution of the three equations there must be a common root of the two polynomials in $u$. Hence, using the resultant once more, we define
\begin{align}
S_\sigma(u)&=\frac{\mathcal R_{22,v}(F_\sigma,m_{\sigma1})}{1+u^2},\nonumber\\
Z_\sigma&=\Res_{u;6,6}(R_\sigma,S_\sigma).
\label{eq:fullzero}
\end{align}
The outer resultant is the determinant of the fixed $12\times12$ Sylvester matrix of two polynomials of degree at most six. It follows that a zero stationary value at regular couplings requires $Z_\sigma=0$. From the homogeneous degrees of the stationary polynomials, we obtain
\begin{equation}
\deg Z_N=96,\qquad \deg Z_C=240.
\end{equation}
Both are nonzero at the auxiliary couplings $q$ in Eq.~\eqref{eq:anchor}, as verified explicitly in Appendix~\ref{app:anchor}, including by a separate Mathematica calculation.

\paragraph{Combining the conditions.}
We define $H$ to be the product of the 21 factors of $P$, the twelve factors just derived for the linear systems, and $Z_N,Z_C$. There are 35 factors, with
\begin{equation}
\deg H=142+39+96+240=517,\qquad H(q)\ne0.
\label{eq:Hdegree}
\end{equation}
The nonvanishing at $q$ follows from the explicit values in Appendix~\ref{app:anchor}. To verify Eq.~\eqref{eq:Himplication}, consider first $P(p)=0$: in this case $H(p)=0$ by construction. Otherwise, the regular calculation is complete, and a vanishing minimum must correspond to one of the configurations for which we just derived a vanishing factor. Hence $H$ has the required property also for $P(p)\ne0$. Although $H$ may also vanish for potentials with nonzero minima, this can only restrict the size of the interval used in the deformation; it cannot invalidate the inference when $H$ is nonzero.

\subsection{The complete quartic BFB criterion}
\label{sec:universal}

We can now apply the deformation to an arbitrary choice of quartic couplings $p$. By homogeneity of $H$, we have
\begin{equation}
H(p+tq)=H(q)t^{517}+\text{lower powers of }t.
\label{eq:Hpath}
\end{equation}
Since $H(q)\ne0$, this polynomial in $t$ cannot vanish identically, regardless of $p$. It has only finitely many zeros. We can therefore always choose a positive rational $\eta$ such that
\begin{equation}
H(p+tq)\ne0,\qquad 0<|t|\le\eta.
\label{eq:interval}
\end{equation}
The origin $t=0$ is excluded deliberately, because the original couplings need not be regular and the original minimum can be zero. Both endpoint potentials are regular, since $P$ divides $H$, and the minimum cannot vanish in either of the two intervals away from zero. We give an explicit way of determining $\eta$ in Appendix~\ref{app:interval}; for rational inputs it only requires rational arithmetic. Thus we do not have to infer whether the original minimum is exactly zero by extrapolating a sequence of numerical minima.

Let $m_p(t)=m(p+tq)$. From Eq.~\eqref{eq:anchorbounds}, for $t_2>t_1$ we have $5(t_2-t_1)/6\le V_{p+t_2q}(K)-V_{p+t_1q}(K)\le7(t_2-t_1)/2$ at every normalized field configuration. Taking the minima gives
\begin{equation}
\frac56(t_2-t_1)\le m_p(t_2)-m_p(t_1)\le\frac72(t_2-t_1).
\label{eq:monotone}
\end{equation}
In particular, $m_p(t)$ is continuous and strictly increasing even if the field configuration that realizes the minimum changes discontinuously.

We now define
\begin{equation}
p_+=p+\eta q,\qquad p_-=p-\eta q
\label{eq:deformedinputs}
\end{equation}
and calculate their normalized quartic minima
\begin{equation}
m_+=m(p_+),\qquad m_-=m(p_-)
\label{eq:samplemin}
\end{equation}
using the regular criterion of Sec.~\ref{sec:regularcriterion}. By Eq.~\eqref{eq:monotone}, $m_-<m(p)<m_+$, and both endpoint minima are nonzero. Thus the complete necessary and sufficient conditions on the original quartic potential are
\begin{equation}
\begin{array}{lll}
m_->0,& m_+>0 &\Longleftrightarrow m(p)>0,\\
m_-<0,& m_+>0 &\Longleftrightarrow m(p)=0,\\
m_-<0,& m_+<0 &\Longleftrightarrow m(p)<0.
\end{array}
\label{eq:completecriterion}
\end{equation}
The first and last cases follow directly when the endpoint signs agree, with the converse following because no zero can occur at nonzero $t$ in the chosen interval. In the second case, the intermediate value theorem implies a zero of $m_p(t)$ between the two endpoints. Equation~\eqref{eq:interval} together with Eq.~\eqref{eq:Himplication} ensures that this zero can occur only at $t=0$. Conversely, if $m(p)=0$, strict monotonicity ensures the opposite endpoint signs. The combination $m_->0,m_+<0$ is impossible.

To apply the criterion in practice, for a given set of quartic couplings $p$, we first construct the polynomial factors of $H$ as described in Secs.~\ref{sec:P} and \ref{sec:H}. We then use the procedure of Appendix~\ref{app:interval} to choose a positive $\eta$ satisfying Eq.~\eqref{eq:interval}, with the fixed couplings $q$ in Eq.~\eqref{eq:anchor}. Next we calculate the smallest potential value among the physical stationary configurations at each of $p-\eta q$ and $p+\eta q$, using Table~\ref{tab:cases} and the regular criterion of Sec.~\ref{sec:regularcriterion}. Finally, the signs of these two values give the BFB properties of the original quartic through Eq.~\eqref{eq:completecriterion}.

In other words, two finite calculations at regular couplings suffice for the BFB classification of the original quartic, including exactly flat directions and potentials that can be made real by rephasing. The mathematical argument applies to arbitrary real coefficient components; the exact implementation uses rational real and imaginary parts. It determines the sign of the normalized minimum, not necessarily its exact value or the configurations that attain it at exceptional couplings. It also does not imply a uniform bound on the computational resources needed for all inputs. An incomplete calculation is not assigned a stability classification.

\section{Analytical examples}
\subsection{Flat directions in the charge-breaking sector}
\label{sec:examples}

Let us illustrate the BFB criterion with a few examples for which the sign of the quartic can be determined analytically. The first example is particularly instructive, since the quartic is strictly positive along every neutral direction, but vanishes along a charge-breaking direction. Consider
\begin{equation}
V_\star=\sum_{e=(ij)}\alpha_e(r_i-r_j)^2+
\sum_e\beta_e(\Rea K_{ij}-\Ima K_{ij})^2,
\label{eq:sos}
\end{equation}
with $\alpha_e,\beta_e>0$. Clearly $V_\star\ge0$. Comparing with Eq.~\eqref{eq:potential}, we identify
\begin{align}
a_i&=2\sum_{e\ni i}\alpha_e,\qquad b_e=-2\alpha_e,\nonumber\\
c_e&=\beta_e,\qquad d_e=i\beta_e.
\label{eq:soscouplings}
\end{align}
Note that $I_d=-\beta_{12}\beta_{23}\beta_{31}\ne0$, but $\Delta_e=0$ for each pair. Hence these couplings are among the exceptional cases discussed in Sec.~\ref{sec:exceptional}. For $V_\star$ to vanish, we require the three $r_i$ to be equal and the real and imaginary parts of every nonzero bilinear to be equal. This can be achieved with the field configuration
\begin{align}
\Phi_1&=\binom{1/\sqrt3}{0},\qquad
\Phi_2=e^{i\pi/4}\binom{1/\sqrt3}{0},\nonumber\\
\Phi_3&=\binom{0}{1/\sqrt3}.
\label{eq:flatfields}
\end{align}
Indeed, $r_1=r_2=r_3=1/3$, $K_{12}=e^{i\pi/4}/3$ and $K_{23}=K_{31}=0$, and hence $V_\star=0$ along this direction. Since the first two doublets are parallel and the third orthogonal to them, it is a charge-breaking direction.

Now consider a neutral configuration. With all three $r_i=1/3$, every bilinear is nonzero, and requiring $\Rea K_{ij}=\Ima K_{ij}$ for all pairs is equivalent to requiring each of their phases to be $\pi/4$ modulo $\pi$. However, the bilinears of neutral fields satisfy
\begin{equation}
K_{12}K_{23}K_{31}=r_1 r_2 r_3>0,
\label{eq:neutralcycle}
\end{equation}
whereas the above choice would give their product a phase of $3\pi/4$ modulo $\pi$. We conclude that no neutral configuration satisfies both sets of conditions. Since the normalized neutral field space is compact, $V_\star$ has a strictly positive neutral minimum and a vanishing minimum in the full field space.

For a concrete example, let $\alpha=(2,3,5)$ and $\beta=(1,2,3)$. The quartic couplings read
\begin{align}
a&=(14,10,16),\qquad b=(-4,-6,-10),\nonumber\\
c&=(1,2,3),\qquad d=(i,2i,3i).
\label{eq:asymflat}
\end{align}
Using the exact BFB criterion, we recover $m(p)=0$ with $\eta=1/32$ without making use of the sum-of-squares form of the potential. We can also study the symmetric choice $\alpha=\beta=(1,1,1)$ and add $\pm(\Tr K)^2/10$ to $V_\star$. Since on the normalized domain these terms are constants, they shift the minimum to exactly $\pm1/10$. This allows us to test the criterion on either side of the flat direction.

As a second example, consider the real-coupling potential
\begin{equation}
V=\Tr K^2-\frac12(\Tr K)^2.
\label{eq:projector}
\end{equation}
It is easy to see that, for a positive semidefinite matrix of rank at most two with nonzero eigenvalues among $\lambda_1,\lambda_2$,
\begin{equation}
\lambda_1^2+\lambda_2^2\ge\frac12(\lambda_1+\lambda_2)^2,
\end{equation}
so that $V\ge0$, with equality when $\lambda_1=\lambda_2$. For normalized fields, this is attained when the eigenvalues are $(1/2,1/2,0)$, which describes a charge-breaking configuration. In contrast, a neutral configuration has eigenvalues $(1,0,0)$ and $V=1/2$. The same general complex-coupling criterion correctly classifies this potential as nonnegative with a flat direction, without requiring a separate real-coupling algorithm.

\subsection{A lower bound on the quartic and explicit unstable field configurations}
\label{sec:physicalcertificates}

In addition to determining whether the potential is BFB, we can use our criterion to obtain information about its sensitivity to the values of the quartic couplings. To see this, recall that for a strictly positive quartic, the potential at $p-\eta q$ is also strictly positive. Then the identity $V_p=V_{p-\eta q}+\eta V_q$ together with Eq.~\eqref{eq:anchorbounds} gives the lower bound
\begin{equation}
 V_p(K)>\frac{5\eta}{6}(\Tr K)^2\qquad(K\ne0\ \text{physical}).
 \label{eq:positivemargin}
\end{equation}
This is a guaranteed lower bound, not necessarily the actual minimum.

Suppose that each of the fifteen real parameters of the quartic potential is changed independently by at most $\delta$. We can estimate the largest change in the potential using $|K_{ij}|^2\le r_i r_j$ and $|\delta d_e|\le\sqrt{2}\delta$. On the normalized domain, define $R=\sum_i r_i^2\ge1/3$, so $\sum_{(ij)}r_i r_j=(1-R)/2$. Then
\begin{align}
 |\delta V|&\le\delta\left[\frac12 R+(2+\sqrt2)\frac{1-R}{2}\right]\nonumber\\
 &\le\frac{5+2\sqrt2}{6}\,\delta<\frac43\delta.
 \label{eq:lipschitz}
\end{align}
Thus, if Eq.~\eqref{eq:positivemargin} holds, changing each parameter by less than $5\eta/8$ preserves strict positivity. For an exactly flat quartic there is no such two-sided neighborhood, since subtracting any positive multiple of $(\Tr K)^2$ gives a negative direction.

For an unstable potential, by contrast, it suffices to give a single field configuration along which the quartic is negative. For this purpose, we can use a physical configuration $X$ at which the positive deformation is negative, since
\begin{equation}
 V_p(X^\dagger X)=V_{p+\eta q}(X^\dagger X)-\eta V_q(X^\dagger X)<0.
\label{eq:negativeoriginal}
\end{equation}
We can even choose rational real and imaginary parts of the twelve Higgs field components: by continuity, a sufficiently close rational configuration remains negative. In the implementation we approximate the fields by rationals with denominators that are powers of two and accept them only if exact substitution into the original potential gives
\begin{equation}
w\equiv\frac{V_p(X^\dagger X)}{(\Tr X^\dagger X)^2}<0.
\label{eq:witness}
\end{equation}
Such a configuration proves instability without requiring knowledge of the global minimum. Moreover, from Eq.~\eqref{eq:lipschitz}, changes of each parameter of magnitude less than
\begin{equation}
\delta<-\frac34 w
\label{eq:negativemargin}
\end{equation}
preserve the negativity at this configuration. The failure of a finite search to find such rational fields, on the other hand, is not evidence for BFB.

As an example, consider the following couplings, denoted by $B_-$ in the comparison of Sec.~\ref{sec:validation}:
\begin{align}
a&=(29,39,49)/10,\qquad b=(-21,-21,-21)/10,\nonumber\\
c&=(2,3,4),\qquad d=(1+i,2-i,-1+2i).
\label{eq:Bminus}
\end{align}
A field configuration along which the quartic is negative is
\begin{equation}
 X=\frac1{16}
 \begin{pmatrix}0&9&2-8i\\10&0&0\end{pmatrix}.
\label{eq:BminusX}
\end{equation}
Direct substitution gives
\begin{equation}
 \frac{V_p(X^\dagger X)}{(\Tr X^\dagger X)^2}
 =-\frac{49}{137780}<0.
\label{eq:Bminusresult}
\end{equation}
Hence, for these couplings, instability is established without resorting to numerical tolerances or relying on any other stationary configurations.

\section{Implementation and comparison with StableWein}
\label{sec:validation}

We have implemented the criterion in Sec.~\ref{sec:universal} using exact rational and algebraic arithmetic. In particular, a negative quartic value along a single physical field configuration is enough to establish instability, whereas for BFB we must account for every physical stationary configuration in the regular calculation. To check the latter, a separate implementation reconstructs the equations and verifies that all their relevant roots and the linear-system candidates have been included. The original couplings and the two deformations are also checked against the interval condition in Eq.~\eqref{eq:interval}. The two implementations follow separate code paths but use the same computer-algebra system (SymPy) for arithmetic. We give further details of these checks in Appendix~\ref{app:audit}.

\subsection{Comparison with existing conditions}
\label{sec:comparison}

It is instructive to compare our results with the publicly available StableWein code~\cite{StableWein,StableWeinCode}. We consider eleven selected sets of quartic couplings, listed explicitly in Table~\ref{tab:benchmarks}. The examples $A$, $B$ and $C$ have complex couplings, while $B_-$ is the unstable potential studied in Eq.~\eqref{eq:Bminus}; it is related to $B$ by subtracting $(\Tr K)^2/20$. The symmetric charged-flat example is obtained from Eq.~\eqref{eq:sos} for $\alpha=\beta=(1,1,1)$, and the two nearby examples by the shifts $\pm(\Tr K)^2/10$. The weighted charged-flat example is Eq.~\eqref{eq:asymflat}, where $\alpha$ and $\beta$ are asymmetric. The real projector potential is Eq.~\eqref{eq:projector}. The singular-flat input in Table~\ref{tab:benchmarks} has the particularly simple potential
\begin{equation}
V=r_3^2+\sum_{e=(ij)}(\Rea K_{ij}-\Ima K_{ij})^2,
\label{eq:singularflat}
\end{equation}
which is manifestly nonnegative and vanishes if only $\Phi_1$ (or only $\Phi_2$) is nonzero. Finally, the zero quartic vanishes for every field configuration.

\begin{table*}[t]
\caption{Quartic couplings used in the comparison with StableWein. The entries of $b$, $c$, and $d$ are ordered as $(12,23,31)$; the potential is normalized as in Eq.~\eqref{eq:potential}.}
\label{tab:benchmarks}
\begin{ruledtabular}
\begin{tabular}{@{}lcccc@{}}
Input & $a$ & $b$ & $c$ & $d$\\\hline
$A$ & $(3,4,5)$ & $(-1,2,-2)$ & $(2,3,1)$ & $(1+i,2-i,-1+2i)$\\
$B$ & $(3,4,5)$ & $(-2,-2,-2)$ & $(2,3,4)$ & $(1+i,2-i,-1+2i)$\\
$B_-$ & $(29,39,49)/10$ & $(-21,-21,-21)/10$ & $(2,3,4)$ & $(1+i,2-i,-1+2i)$\\
$C$ & $(5,7,9)$ & $(1,-1,2)$ & $(-3,-2,-4)$ & $(1+i,2-i,-1+2i)$\\
Symmetric charged flat & $(4,4,4)$ & $(-2,-2,-2)$ & $(1,1,1)$ & $(i,i,i)$\\
Charged flat $+1/10$ & $(21,21,21)/5$ & $(-9,-9,-9)/5$ & $(1,1,1)$ & $(i,i,i)$\\
Charged flat $-1/10$ & $(19,19,19)/5$ & $(-11,-11,-11)/5$ & $(1,1,1)$ & $(i,i,i)$\\
Weighted charged flat & $(14,10,16)$ & $(-4,-6,-10)$ & $(1,2,3)$ & $(i,2i,3i)$\\
Real projector flat & $(1,1,1)$ & $(-1,-1,-1)$ & $(2,2,2)$ & $(0,0,0)$\\
Singular flat & $(0,0,2)$ & $(0,0,0)$ & $(1,1,1)$ & $(i,i,i)$\\
Zero quartic & $(0,0,0)$ & $(0,0,0)$ & $(0,0,0)$ & $(0,0,0)$
\end{tabular}
\end{ruledtabular}
\end{table*}

For the comparison we use three modes of StableWein. Mode 1 tests the first necessary conditions (NCL1) obtained from the two-doublet submodels, whereas mode 3 imposes the more restrictive conditions NCL1--NCL4, including a numerical scan over the relevant angular and orbit-space variables. Mode 4 numerically minimizes the full potential. We use the public routines at the fixed repository commit specified in Ref.~\cite{StableWeinCode}, without unitarity constraints or neural-network filtering, with unchanged formulas in a Wolfram kernel using the virtual-machine compilation target. The mode-3 grid parameters are $(17,40,0)$, giving grid sizes $(5148,75113,0)$; for mode 4 we use field-bound inputs $(1,2,5,10)$ with the recorded random seeds. Details of the matching of the two coupling conventions are given in Appendix~\ref{app:external}.

\begin{table*}[t]
\caption{Comparison with StableWein for the eleven parameter sets in Table~\ref{tab:benchmarks}. T (F) indicates that a given StableWein test is passed (failed). StableWein tests strict positivity, so its rejection of a nonnegative potential with a flat direction is consistent with our result. Mode 4 was run on the six nonflat configurations only.}
\label{tab:external}
\begin{ruledtabular}\begin{tabular}{@{}lcccc@{}}
Input&Our quartic classification&Mode 1&Mode 3&Mode 4\\\hline
$A$&Strictly positive&T&T&T\\
$B$&Strictly positive&T&T&T\\
$B_-$&Unstable&T&F&F\\
$C$&Unstable&T&F&F\\
Symmetric charged flat&Flat nonnegative&T&F&---\\
Charged flat $+1/10$&Strictly positive&T&T&T\\
Charged flat $-1/10$&Unstable&T&F&F\\
Weighted charged flat&Flat nonnegative&T&F&---\\
Real projector flat&Flat nonnegative&F&F&---\\
Singular flat&Flat nonnegative&F&F&---\\
Zero quartic&Flat nonnegative&F&F&---
\end{tabular}\end{ruledtabular}
\end{table*}

The results are displayed in Table~\ref{tab:external}. For all six nonflat examples, our result agrees with the results of modes 3 and 4: all three strictly positive potentials pass the tests, and the three unstable potentials fail them. Note that $B_-$ and $C$ satisfy the mode-1 necessary conditions even though they are not BFB, demonstrating the importance of testing additional configurations. For the five flat examples, we find vanishing minima, whereas mode 3 rejects them. There is no contradiction here, since the latter tests for strictly positive quartics. Mode 4 was not applied to these flat examples. These comparisons illustrate the operation of our criterion; they are not intended as a statistical comparison of accuracy or a comparison of execution times.

\subsection{Checks for singular couplings and nearly flat directions}
\label{sec:boundarychecks}

Since an exactly flat direction has a different physical significance from a direction with a small positive or negative quartic, it is important to check that the implementation distinguishes these cases without relying on a numerical tolerance. To this end, we first generalize the example in Eq.~\eqref{eq:sos} by replacing $r_i-r_j$ by $r_i/t_i-r_j/t_j$, with $t_i>0$. For $t=(1,2,1)$, $\alpha=(2,3,5)$ and $\beta=(1,2,3)$, the couplings are
\begin{align}
a&=(14,5/2,16),\qquad b=(-2,-3,-10),\nonumber\\
c&=(1,2,3),\qquad d=(i,2i,3i).
\label{eq:weightedflat}
\end{align}
A configuration at which the potential vanishes is
\begin{equation}
 X_0=\frac12\begin{pmatrix}1&1+i&0\\0&0&1\end{pmatrix},
\label{eq:weightedX}
\end{equation}
for which $r=(1/4,1/2,1/4)$ and $K_{12}=(1+i)/4$. All the squared terms vanish; as in Sec.~\ref{sec:examples} this flat direction cannot be realized with neutral fields. All three $\Delta_e$ vanish, so this is also a test of the procedure in Sec.~\ref{sec:exceptional}. Adding $\kappa(\Tr K)^2$ makes the normalized minimum equal to $\kappa$. We tested $\kappa=0,\pm10^{-12}$, and recovered the expected signs. Further checks involve rephasings, permutations of the doublets, and the real quartic in Eq.~\eqref{eq:projector}.

We also tested the criterion on another sum-of-squares potential with different constraints on the complex bilinears, and on a potential that depends only on the $r_i$. For both, the exact signs of the normalized minima at three parameter points are known analytically (see Appendix~\ref{app:additionalexamples}). All six of these inputs were classified correctly and their results verified. The eleven classifications of Table~\ref{tab:external} passed the separate verification, as did ten additional stress-test classifications near degenerate or flat potentials, including $p=\pm10^{-80}q$. Positive lower bounds were obtained for seven strictly positive inputs, and explicit rational field configurations with negative quartics were checked for six unstable inputs. We also verified the polynomials at $q$ using a separate Wolfram Language calculation. These checks and the limitations of the implementation are explained in Appendices~\ref{app:anchor} and~\ref{app:audit}.

\section{Conclusions}
\label{sec:conclusions}

In this paper, we have extended the analysis of the boundedness from below of the Weinberg 3HDM with real quartic couplings to the case of complex couplings. The main difficulty in this extension is that, in general, only two of the phases of the three complex couplings can be removed by rephasing the Higgs doublets. Furthermore, one must examine both neutral and charge-breaking directions.

We showed that, by varying the potential in terms of the original Higgs fields, we can classify the stationary configurations according to the number of nonvanishing doublets in the neutral case and the number of nonzero components of the null eigenvector of the Gram matrix in the charge-breaking case. For generic couplings, this reduces the problem to 18 configurations obtainable from linear systems and up to six solutions of two coupled polynomial equations in each of the neutral and charge-breaking sectors. Hence we need to examine at most 30 candidates for the minimum, without assuming an invertible matrix of the couplings multiplying the squared doublet magnitudes.

We further showed how to extend the criterion to the special values of the quartic couplings for which the stationary equations become singular. By constructing a strictly positive auxiliary potential and a polynomial whose nonvanishing precludes a zero minimum, we can determine the signs of the minima of two nearby regular potentials and thereby establish necessary and sufficient conditions in all cases. In particular, the conditions distinguish strict positivity from a quartic that is nonnegative but possesses flat directions. We illustrated the physical importance of this distinction with examples of flat directions that exist exclusively in the charge-breaking sector, although the quartic is strictly positive in the neutral sector. We also obtained a lower bound for strictly positive potentials and explicit negative directions for unstable ones.

The code implements the exact criterion for rational real and imaginary parts of the couplings. For the selected nonflat examples, our results agree with the more restrictive StableWein tests and numerical minimization, while the treatment of exactly flat potentials follows directly from the distinction between strict positivity and nonnegativity. The exact algebraic calculation may be computationally expensive for some input couplings; the comparisons do not establish a general performance advantage. The conditions derived here apply to the Weinberg quartic, not the unrestricted 3HDM. Extending the analysis to the full quadratic-plus-quartic potential in the presence of flat directions, or determining the complete set of minimizing fields for singular couplings, are separate questions that we leave for future work.

\section*{Data and software availability}
The code associated with this work, including the exact rational-input BFB classifier, the verification routines, benchmark inputs, exact certificates and reproducibility checks, is publicly available at \url{https://github.com/fayez0/Complex_3HDM_BFB}. The repository also contains documentation and selected validation records. The accompanying validation archive provides further benchmark decisions, certificate-verification records, and historical execution logs underlying the checks reported in this work.

\begin{acknowledgments}
F.~A.-A. thanks SOKN Engineering for their hospitality. The authors used OpenAI ChatGPT to assist with algebraic calculations, code development, and preparation of the manuscript, including its revision. The authors take full responsibility for the content of the paper.
\end{acknowledgments}

\appendix
\section{Explicit polynomial phase equations}
\label{app:rows}
We give the polynomial expressions entering Eq.~\eqref{eq:FG}. Recall that $\cos\psi_e=\mathcal C_e/D$ and $\sin\psi_e=\mathcal S_e/D$, where $D=(1+u^2)(1+v^2)$. We first define the numerators
\begin{equation}
\widehat w_e=(\Rea d_e)\mathcal S_e+(\Ima d_e)\mathcal C_e,
\qquad \widehat h_i=\widehat w_{o(i)}.
\end{equation}
Here $\widehat w_e=Dw_e$, with $w_e$ defined in Eq.~\eqref{eq:qw}. As before, $o(1)=23$, $o(2)=31$ and $o(3)=12$; $j,k$ denote the two pairs containing doublet $i$.

For neutral fields, multiplying $E_i$ of Eq.~\eqref{eq:neutralm} by $D$ gives
\begin{equation}
\widehat E_i=\Ima(d_jd_k)\mathcal C_{o(i)}
-\Rea(d_jd_k)\mathcal S_{o(i)}.
\end{equation}
Therefore
\begin{equation}
m_N=D\ell_N=(A+C_0)\widehat h+\widehat E.
\end{equation}
The two equations follow by equating its first and second components to its third.

For charge-breaking fields, we have $\widetilde d_e=-d_e/\Delta_e$. Thus $h_i$ and $k_i=(Mh)_i$ can be written as
\begin{align}
h_i&=-\frac{\widehat w_{o(i)}}{D\Delta_{o(i)}},\\
k_i&=\frac{\widehat E_i-c_j\widehat w_k-c_k\widehat w_j}{D\Delta_j\Delta_k}.
\end{align}
In order to eliminate the coupling denominators as well as the trigonometric ones, multiply by $D\prod_e\Delta_e$, giving
\begin{align}
\mathsf H_i&=-\widehat w_{o(i)}\Delta_j\Delta_k,\nonumber\\
\mathsf T_i&=\Delta_{o(i)}(\widehat E_i-c_j\widehat w_k-c_k\widehat w_j),\nonumber\\
m_C&=A\mathsf T+\mathsf H.
\end{align}
For example, for $i=1$ the two pairs containing doublet 1 are $(12)$ and $(31)$, and hence
\begin{align}
\mathsf T_1&=\Delta_{23}(\widehat E_1-c_{12}\widehat w_{31}
-c_{31}\widehat w_{12}),\nonumber\\
\mathsf H_1&=-\widehat w_{23}\Delta_{12}\Delta_{31}.
\end{align}
The other entries follow by cyclic permutation. By construction,
\begin{equation}
m_C=D\left(\prod_e\Delta_e\right)(Ak+h).
\end{equation}
For real finite phase coordinates and nonzero $\Delta_e$ this common factor cannot change the solutions of the phase equations. Since $\widehat w_e$ is linear in the quartic couplings, $\widehat E_i$ and $\Delta_e$ are quadratic, the homogeneous coefficient degrees of $m_N$ and $m_C$ are two and five, respectively. Each is of degree at most two in each phase coordinate. We retain these homogeneous forms when constructing $P$ and $H$.

\section{Exact checks of the auxiliary potential}
\label{app:anchor}
The deformation argument requires that none of the factors of $H$ vanish at the auxiliary couplings $q$. Evaluating the twenty-one regularity factors at Eq.~\eqref{eq:anchor} gives
\begin{align}
I_d&=5,\qquad(\Delta_{12},\Delta_{23},\Delta_{31})=(2,4,11),\nonumber\\
P_N^{\rm phase}&=(27600,19600,84880,-5232),\nonumber\\
P_C^{\rm phase}&=(946598400,579736576,\nonumber\\
&\hspace{3.7em}18213352960,-11203185664),\nonumber\\
P^{\perp}&=(11,13,12),\qquad P^{N\,\mathrm{pair}}=(41,29,-4),\nonumber\\
P^{\mathrm{split}}&=(4681,2689,-556).
\end{align}
The pair-dependent entries use the order $(12,23,31)$, and the four-component phase rows follow Eqs.~\eqref{eq:phasezero} and~\eqref{eq:phaseobstructions} in that order. The twelve factors for stationary configurations with zero quartic obtained from the linear systems are
\begin{equation}
\begin{aligned}
&(5,6,7),\quad(30,42,35),\quad(544,604,-124),\\
&\qquad(26656,15100,-4464)
\end{aligned}
\end{equation}
for one nonzero doublet, two orthogonal doublets, two parallel doublets, and three doublets of which two are parallel and one is orthogonal, respectively. All are nonzero.

For stationary solutions of the remaining phase equations having zero quartic, the neutral polynomials are
\begin{align}
R_N={}&80(1061u^6+332u^5-3281u^4+932u^3\nonumber\\
&+2379u^2-1752u+345),\nonumber\\
S_N={}&80(539u^6+1918u^5+829u^4-1040u^3\nonumber\\
&-1043u^2-910u+883).
\end{align}
and the charged polynomials are
\begin{align}
R_C={}&18213352960u^6+16433387520u^5\nonumber\\
&-49677365760u^4-2798766080u^3\nonumber\\
&+27908221440u^2-10578923520u+946598400,\nonumber\\
S_C={}&-178309120u^6+2370283520u^5\nonumber\\
&+4082186240u^4-1208064000u^3\nonumber\\
&-2456565760u^2-418795520u+604538880.
\end{align}
The greatest common divisors of $(R_N,S_N)$ and $(R_C,S_C)$ are nonzero constants, equal to $80$ and $28160$ in the recorded integer convention. Therefore both outer resultants are nonzero. Their exact integer values, also reproduced in Mathematica, are supplied in the machine-readable certificate. Together with the values above, this verifies $H(q)\ne0$. A separate Wolfram Language calculation, starting from the direct angular matrices, reproduced all four degree-six polynomials coefficient by coefficient, as well as the two outer resultants as exact integers. The numbers of real roots of $R_N$ and $R_C$ at $q$ are four and six, respectively. This checks the auxiliary-potential calculation, not a second implementation of the complete criterion.

\section{External conventions and reproducibility}
\label{app:external}
To compare with StableWein, we must first match the ordering of the pairs of doublets and the phase convention. StableWein orders the pair-indexed couplings by the doublet absent from each pair, $(23,31,12)$, while our order is $(12,23,31)$. We leave $a$ unchanged, permute $b,c,|d|$ by $(2,3,1)$, and append
\begin{equation}
\epsilon=\arg(d_{12}d_{23}d_{31}).
\end{equation}
When all coefficients are nonzero, doublet rephasings place this phase on the coupling for its first pair and make the other two phase-sensitive couplings real and nonnegative. If one coefficient vanishes, the product has no defined phase; all nonzero phase-dependent couplings can then be made real and nonnegative, and we set the phase parameter to zero for this comparison. There is no additional factor of two: the sum of StableWein's $d_e e^{i\epsilon_e}/2$ term and its Hermitian conjugate equals the real-part interaction in Eq.~\eqref{eq:potential}.

We checked this map with three exact polynomial identities, comparing the public potential functions with the quartic constructed directly from $K=X^\dagger X$. All three differences vanish. The gauge used for these checks is $\Phi_1=(0,1)^T$, with the other four complex components unrestricted. This matters because the second and third public functions fix the first nonzero field component to one.

The comparison scripts fetch the pinned notebook and check its recorded Wolfram-expression SHA256 hash before evaluating the required computational cells. The kernel version, grids, field bounds, seeds, and outputs are retained. Calling the low-level routines avoids front-end documentation and unused neural-network assets without changing the published tests. The third-party notebook itself is not redistributed.

\section{Determining all phase solutions}
\label{app:roots}
For rational input, we factor the polynomial obtained by eliminating $v$, isolate its real roots and determine all the corresponding common roots in $v$ over the relevant algebraic number field. Repeated polynomial roots are counted once as distinct solutions, rather than dropping a distinct solution sharing a projection. Only factors violating the nonzero phase-dependent quantities and normalization conditions of Secs.~\ref{sec:neutral} and~\ref{sec:charged} are removed. The signs of the squared magnitudes and the condition in Eq.~\eqref{eq:PSD} are determined by exact real-algebraic arithmetic.

When necessary, we introduce a new coordinate $t=u+kv$ (a separating linear form) that distinguishes the distinct phase solutions. This is a standard method for obtaining a univariate representation of polynomial systems~\cite{RUR,RURRecent}. In our case a finite range can be given explicitly: two distinct points $(u_1,v_1)$ and $(u_2,v_2)$ have the same value of $t$ if
\begin{equation}
(u_1-u_2)+k(v_1-v_2)=0.
\end{equation}
If $v_1=v_2$ no $k$ is excluded, and otherwise at most one $k$ is excluded. Since at most six distinct complex solutions remain, there are at most $\binom62=15$ pairs. Hence at least one of $k=0,\ldots,15$ distinguishes every pair. This gives a finite range for choosing the coordinate, not a bound on the cost of the exact arithmetic. The code uses a conservative search budget and reports unresolved arithmetic explicitly. Phase endpoints must be included using other coordinate charts unless they are excluded by Eqs.~\eqref{eq:phasezero} and~\eqref{eq:phaseobstructions}.

\section{Choosing the deformation interval}
\label{app:interval}
To construct a positive $\eta$ satisfying Eq.~\eqref{eq:interval}, it is not necessary to find the roots of the full degree-517 polynomial. Consider one of the homogeneous factors of $H$ after substitution of $p+tq$. It is not identically zero because it is nonzero at $q$. Remove any factor of $t$ at the origin, defining
\begin{equation}
f(t)=t^\ell h(t),\quad h(t)=\sum_{j=0}^n c_j t^j,\quad h(0)\ne0.
\end{equation}
We require that $h$ have no zeros for $|t|\le\eta$. For $t\in[0,\eta]$, we can write $h$ as a sum of the nonnegative Bernstein basis polynomials $\binom nk(t/\eta)^k(1-t/\eta)^{n-k}$ with coefficients
\begin{equation}
\beta_k=\sum_{j=0}^k c_j\eta^j\frac{\binom{k}{j}}{\binom{n}{j}},\qquad k=0,\ldots,n.
\label{eq:bernstein}
\end{equation}
If all the coefficients have the same strict sign, then $h$ has that sign throughout the interval. We repeat this for $h(-t)$ to cover the negative interval. Halving a positive rational $\eta$ eventually succeeds since all coefficients tend to the nonzero constant $c_0$.

Alternatively, an explicit sufficient bound can be obtained directly from the polynomial coefficients. For a nonconstant $h$, choose
\begin{equation}
\eta_h=\min\left\{1,\frac{|c_0|}{2\sum_{j=1}^n|c_j|}\right\}.
\label{eq:dominance}
\end{equation}
For $|t|\le\eta_h$, the magnitude of the sum of all the nonconstant terms is at most $\eta_h\sum_{j=1}^n|c_j|\le |c_0|/2$. Hence $h(t)$ cannot vanish. This bound also makes every nonconstant contribution to Eq.~\eqref{eq:bernstein} smaller in magnitude (in total) than $|c_0|$, since the binomial ratios are between zero and one. We take the smallest bound over all nonconstant factors (constant nonzero factors require no restriction). For rational inputs this procedure involves only rational arithmetic. The implementation tries halving first and uses Eq.~\eqref{eq:dominance} if the allotted steps are exhausted.

\section{Further analytical examples}
\label{app:additionalexamples}
We consider a second sum-of-squares potential with different constraints on the bilinears:
\begin{align}
V_0={}&2(r_1-r_2/5)^2+3(r_2/5-r_3)^2+5(r_3-r_1)^2\nonumber\\
&+(x_{12}+2y_{12})^2+2(2x_{23}-3y_{23})^2\nonumber\\
&+3(3x_{31}+y_{31})^2,
\end{align}
where $x_e=\Rea K_{ij}$ and $y_e=\Ima K_{ij}$. Comparing with Eq.~\eqref{eq:potential}, we obtain
\begin{align}
a&=(14,2/5,16),\qquad b=(-4/5,-6/5,-10),\nonumber\\
c&=(5/2,13,15),\qquad d=(-3/2-2i,-5+12i,12-9i).
\end{align}
All three $\Delta_e$ vanish, and $d_{12}d_{23}d_{31}=306-759i/2$. The field matrix
\begin{equation}
X_0=\begin{pmatrix}1&2-i&0\\0&0&1\end{pmatrix}
\end{equation}
has $\Tr X_0^\dagger X_0=7$ and $V_0(X_0^\dagger X_0)=0$. Since the potential is nonnegative by construction, after adding $\kappa(\Tr K)^2$ its normalized minimum is $\kappa$. We test $\kappa=0,\pm10^{-4}$.

For comparison, let $c=d=0$, so that the potential depends only on the $r_i$. For
\begin{align}
A&=\begin{pmatrix}4&1&-1\\1&6&0\\-1&0&8\end{pmatrix},\quad
r_*=\frac1{48}(23,11,14)^T,\nonumber\\
m_*&=\frac{89}{96},
\end{align}
the leading principal minors of $A$ are $4,23,178$, so $A$ is positive definite. Using $Ar_*=2m_*\one$ and $\one^Tr_*=1$, and writing $S=\one^Tr$, we have
\begin{equation}
\frac12r^TAr-m_*S^2=\frac12(r-Sr_*)^TA(r-Sr_*)\ge0.
\end{equation}
All entries of $r_*$ are positive and realizable by physical Higgs doublets, so the stated minimum is attained. Subtracting $89S^2/96$ and $179S^2/192$ gives potentials with normalized minima zero and $-1/192$, respectively. Thus these six parameter choices have reference signs established without solving the phase equations.

\section{Verification of the implementation}
\label{app:audit}

\subsection{Completeness of the stationary-point calculation}
The separate verification program checks the linear-system candidates for the eighteen configurations in Sec.~\ref{sec:sparse}, reconstructs the direct phase equations, reproduces the polynomial obtained by elimination and isolates all its real roots. It determines the compatible second coordinates and checks that each distinct permitted solution is represented exactly once (by requiring disjoint isolating intervals), that the exclusions and signs required for physical fields are correct, and that the potential values are reproduced. Merely checking the values at returned points cannot exclude a missing negative direction. The program also checks Eq.~\eqref{eq:interval}, both deformations of Eq.~\eqref{eq:deformedinputs} and their signs. If a negative physical configuration is exhibited, it is unnecessary to examine the remaining points to prove instability; there is no corresponding shortcut for a positive minimum.

All eleven original-input decisions in the StableWein comparison passed verification. Nine deliberately altered records (including omitted or duplicated phase roots, altered linear-system data or phase coordinates, an unrelated sample, and an incorrect classification) were rejected. The independent implementation does not import the solver's geometry or root-enumeration routines; both programs use SymPy for arithmetic. These checks test the implementation, rather than constituting a formal proof-assistant verification or an independent specialist assessment of the mathematical derivation. Rational fields with a negative quartic can be checked separately using only the Python standard library.

\subsection{Tests near singular couplings and at very different scales}
For the potential in Eq.~\eqref{eq:weightedflat}, we tested $\kappa=0,\pm10^{-12}$ as described in the main text. Further tests used rational rephasings, an odd permutation of the doublets with the required conjugation of the complex couplings, a purely magnitude-dependent flat continuum and shifts by $\pm10^{-12}(\Tr K)^2$ of Eq.~\eqref{eq:projector}. Symbolic covariance under all six permutations was checked; only selected transformed inputs underwent the complete sign calculation.

We tested the interval construction separately for $h(t)=t+10^{-80}$. Starting at unity, more than 256 halvings are needed, whereas Eq.~\eqref{eq:dominance} gives $\eta=1/(2\times10^{80})$, satisfying the exact Bernstein checks. A separate integration test at $p=q$ disabled the halving procedure, used this bound and completed both sample verifications.

Two preliminary stress calculations exhausted memory without returning a classification. For potentials proportional to $q$, unnecessary expansion can be avoided. For any homogeneous factor $P_j$ of $H$, of degree $d_j$,
\begin{equation}
P_j(\lambda q+tq)=P_j(q)(\lambda+t)^{d_j}.
\end{equation}
A separate program reconstructs the factor values at $q$ and checks input proportionality, the path identities and the Bernstein inequalities. For general nonzero input we remove an overall scale by writing
\begin{equation}
p=\lambda\bar p,\qquad \lambda=\max_\alpha|p_\alpha|>0,
\end{equation}
with $p_\alpha$ ranging over the fifteen real coefficient components. The quartic sign is unchanged, and the deformation interval rescales as $\eta_p=\lambda\eta_{\bar p}$. Relative hierarchies of couplings still affect the cost. Both inputs $p=\pm10^{-80}q$ passed classification and complete verification, and so did the eight other boundary inputs, giving ten stress inputs distinct from the forced interval integration test.

Positive lower bounds were obtained for seven distinct strictly positive inputs, using verified positive-sample calculations, and rational configurations with negative quartic were checked for six distinct unstable inputs. The six reference potentials in Appendix~\ref{app:additionalexamples} also completed exact classification and verification. Four initially completed within a combined 300-second budget; the remaining two decisions passed separate verification after the initial verification timed out. Failed or unfinished attempts are not counted as successful tests. The stress and analytical reference tests are distinct from the seventeen software regression tests, which cover input checks, repeated roots, the interval and stored-result verification.

\subsection{Public implementation}
The rational-input interface checks the coefficient arrays (including rejecting duplicate JSON keys and binary floating-point literals), requires enabled Python assertions, verifies the result before recording a successful classification, and prevents incomplete computations from leaving a successful result record. Separate commands verify saved results or directly evaluate rational field configurations. Symbolic records are intended for trusted locally generated research data. The checks described here are targeted tests, not statistical estimates of accuracy or speed. The exact arithmetic may be demanding, and no uniform time or memory bound is claimed.

\end{document}